\documentclass[a4paper]{spie}

\usepackage{amsmath,amsfonts,amssymb}
\usepackage{graphicx}
\usepackage[colorlinks=true, allcolors=blue]{hyperref}
\usepackage[symbol]{footmisc}

\title{HiPERPOL: a polarimetry module for HiPERCAM on the GTC}

\author[a,b,$*$]{V. S. Dhillon}
\author[c]{E. J. Harvey}
\author[d]{C. M. Dubbeldam}
\author[a]{S. P. Littlefair}
\author[a,e]{M. J. Dyer}
\author[a]{S. D. Dixon}
\author[a]{T. Gamble}
\author[a]{P. Kerry}
\affil[a]{Astrophysics Research Cluster, School of Mathematical and Physical Sciences, University of Sheffield, Sheffield S3 7RH, UK}
\affil[b]{Instituto de Astrof\'{i}sica de Canarias, E-38205 La Laguna, Tenerife, Spain}
\affil[c]{UK Astronomy Technology Centre, Royal Observatory Edinburgh, Edinburgh EH9 3HJ, UK}
\affil[d]{Centre for Advanced Instrumentation, Department of Physics, University of Durham, Durham DH1 3LE, UK}
\affil[e]{Research Software Engineering, University of Sheffield, Sheffield, S1 4DP, UK}

\authorinfo{$^*$Send correspondence to VSD: E-mail: vik.dhillon@sheffield.ac.uk}

\begin{document} 
\maketitle

\begin{abstract}
HiPERPOL will be a polarimetry module that feeds light into HiPERCAM,
the quintuple-beam, high-speed astronomical imager mounted on the
10.4\,m Gran Telescopio Canarias (GTC) on La Palma. HiPERPOL will
provide linear and circular imaging polarimetry across a $\sim$30''
field of view in five colours ($ugriz$) simultaneously, on sub-second
timescales. The great aperture of the GTC will allow the detection of
10\%/1\% polarisation in objects as faint as $g\sim25/23$\,mag in 1
hour of exposure. Subject to funding, HiPERPOL is expected to see
first light at the end of 2029.
\end{abstract}


\section{INTRODUCTION}
\label{sec:intro}

Light is an electromagnetic wave that oscillates perpendicularly to
its direction of propagation. If the plane of oscillation of the
electric field component fluctuates randomly in time, the light is
referred to as unpolarised. But the radiation from astronomical
objects is rarely {\em completely} unpolarised. Instead, some fraction
of the light will have a preferred plane of oscillation that is either
static (linear polarisation) or rotates (circular polarisation) in
time. Encoded within this polarisation signal is information about the
astronomical source that can not be obtained in any other way. For
example, polarisation is the most direct method of detecting magnetic
fields in astronomy (e.g. \cite{mundell13}$^,$ \cite{buckley17}), and it
is also produced by scattered radiation, revealing the geometry of
otherwise unresolved (e.g. \cite{leonard06}) or hidden
(e.g. \cite{antonucci85}) objects.

Since the detectors used in optical astronomy, which are predominantly
charge-coupled devices (CCDs), are not sensitive to polarisation, it
is necessary to use optics to convert any polarisation signal present
into a flux modulation, which {\em can} be measured by CCDs. This is
typically achieved using an {\em analyser}, which splits the incoming
light into two orthogonal planes of polarisation, known as the
ordinary ($o$) and extraordinary ($e$) beams, that are spatially
separated on the detector. The difference in flux between the
resulting two images of the astronomical source can then be used to
measure its polarisation. Hence, because astronomical polarimetry
relies on these flux {\em differences}, which are typically small, one
needs a large number of photons to overcome the noise. Therefore,
polarimetry is most effective on the largest-aperture telescopes.

For this reason, we plan to build a new astronomical polarimeter
called HiPERPOL on the world's largest-aperture optical telescope --
the 10.4\,m Gran Telescopio Canarias (GTC) on La Palma.

\section{Design and performance of HiPERPOL}

\begin{figure}[ht]
  \begin{center}
    \begin{tabular}{c}
      \includegraphics[width=7.7cm]{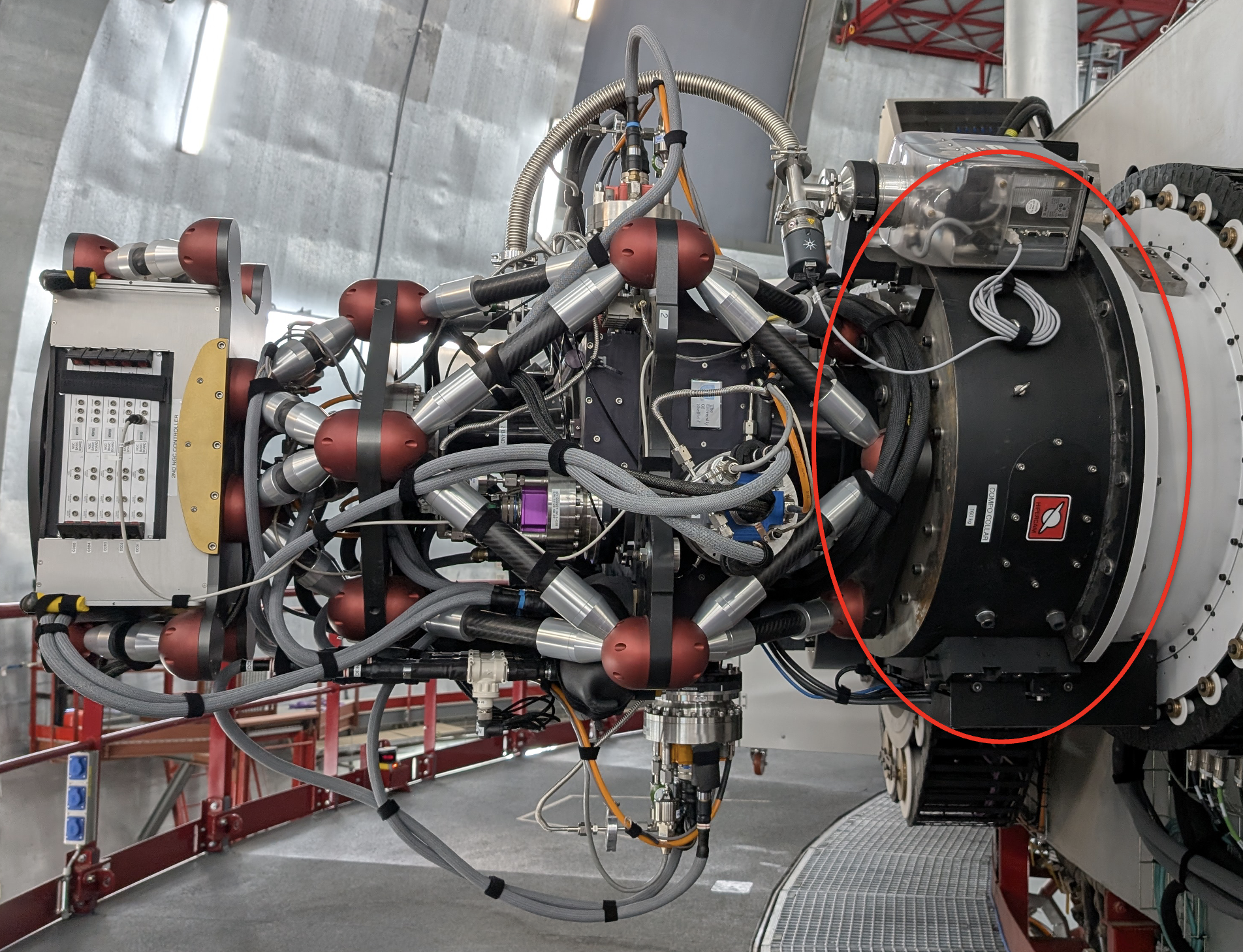}~\includegraphics[width=9.0cm]{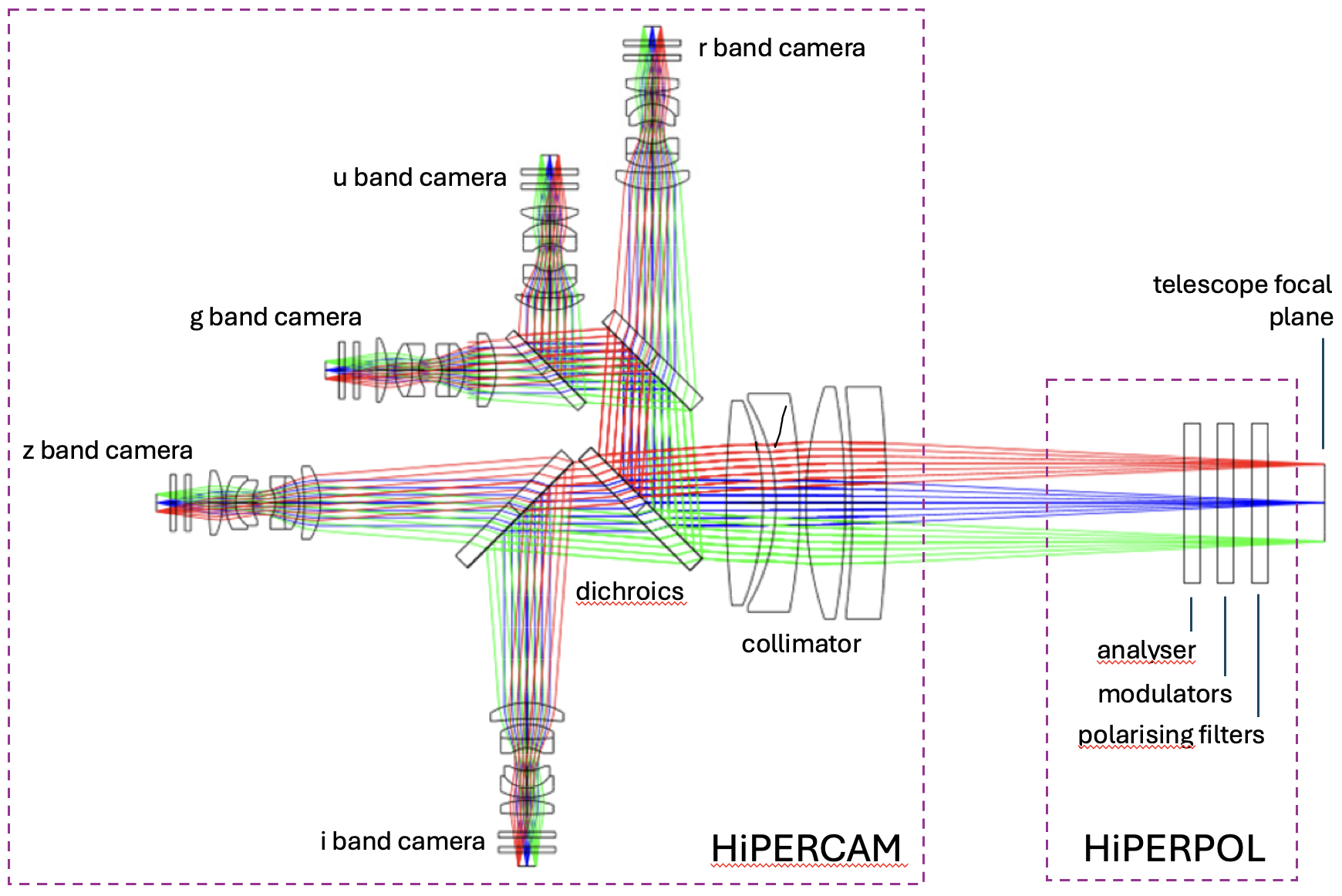}
    \end{tabular}
  \end{center}
  \caption[optics]{\label{fig:optics} {\em Left:} HiPERCAM on the
    Folded Cassegrain Focus of the GTC \cite{dhillon21}. The red oval
    indicates the mounting collar in which the HiPERPOL polarimetry
    module will be located.  {\em Right:} Ray trace through the
    HiPERCAM optics. The two dashed boxes enclose the components of
    HiPERCAM and HiPERPOL (the latter is only shown
    schematically). Light from the GTC enters at the right and first
    passes through the HiPERPOL optics, composed of a wheel containing
    polarisers and a depolariser for calibration, a half-wave plate
    (for linear polarisation) or quarter-wave plate (for circular
    polarisation) modulator, and then a Wollaston prism analyser. The
    diverging light then enters HiPERCAM, where it is first
    collimated, then split into $ugriz$ colours by the 4 dichroic
    beamsplitters, and finally re-imaged onto the 5 CCD detectors.}
\end{figure} 

HiPERPOL will feed light to the high-speed, quintuple-band imager
HiPERCAM, which is now permanently mounted on the GTC. This is a
faster, less risky and much more cost-effective approach than building
a standalone polarimeter from scratch, and it would enable HiPERPOL to
benefit from the unique features of HiPERCAM -- its unrivalled
sensitivity, five simultaneous optical colours, and high-speed
capability \cite{dhillon21}.

\begin{figure}[bh]
  \begin{center}
    \begin{tabular}{c} 
      \includegraphics[width=80mm]{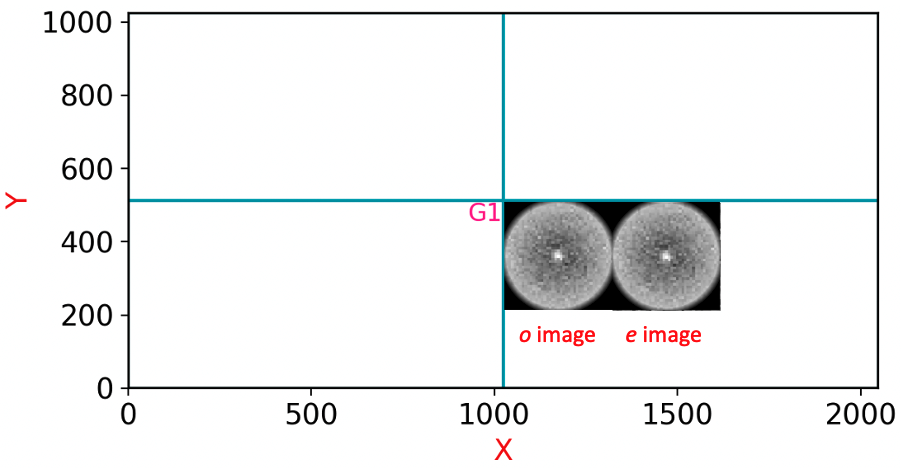}
    \end{tabular}
  \end{center}
  \caption[ccd]{\label{fig:ccd} Schematic showing one of the five
    HiPERCAM CCDs, with an image area of 2048$\times$1024 pixels. The
    HiPERPOL optical design would give two non-overlapping images of
    the source with orthogonal polarisations, each of diameter
    $\sim$30'' (370 pixels) and separated by $\sim$30''. The
    two beams will be positioned as close to the centre of the CCD as
    possible without overlapping the borders between the four CCD
    outputs, so as to avoid any errors due to the different electronic
    gains. A special routine in the HiPERCAM data reduction pipeline
    will be provided to perform aperture photometry of the two images
    of the target, subtracting the sky from an annulus around each
    image. Only the rectangular area encompassing the two images of
    the target and associated sky needs to be read out, allowing even
    higher frame rates.}
\end{figure}

\begin{figure}[ht]
  \begin{center}
    \begin{tabular}{c}
      \includegraphics[width=86.4mm]{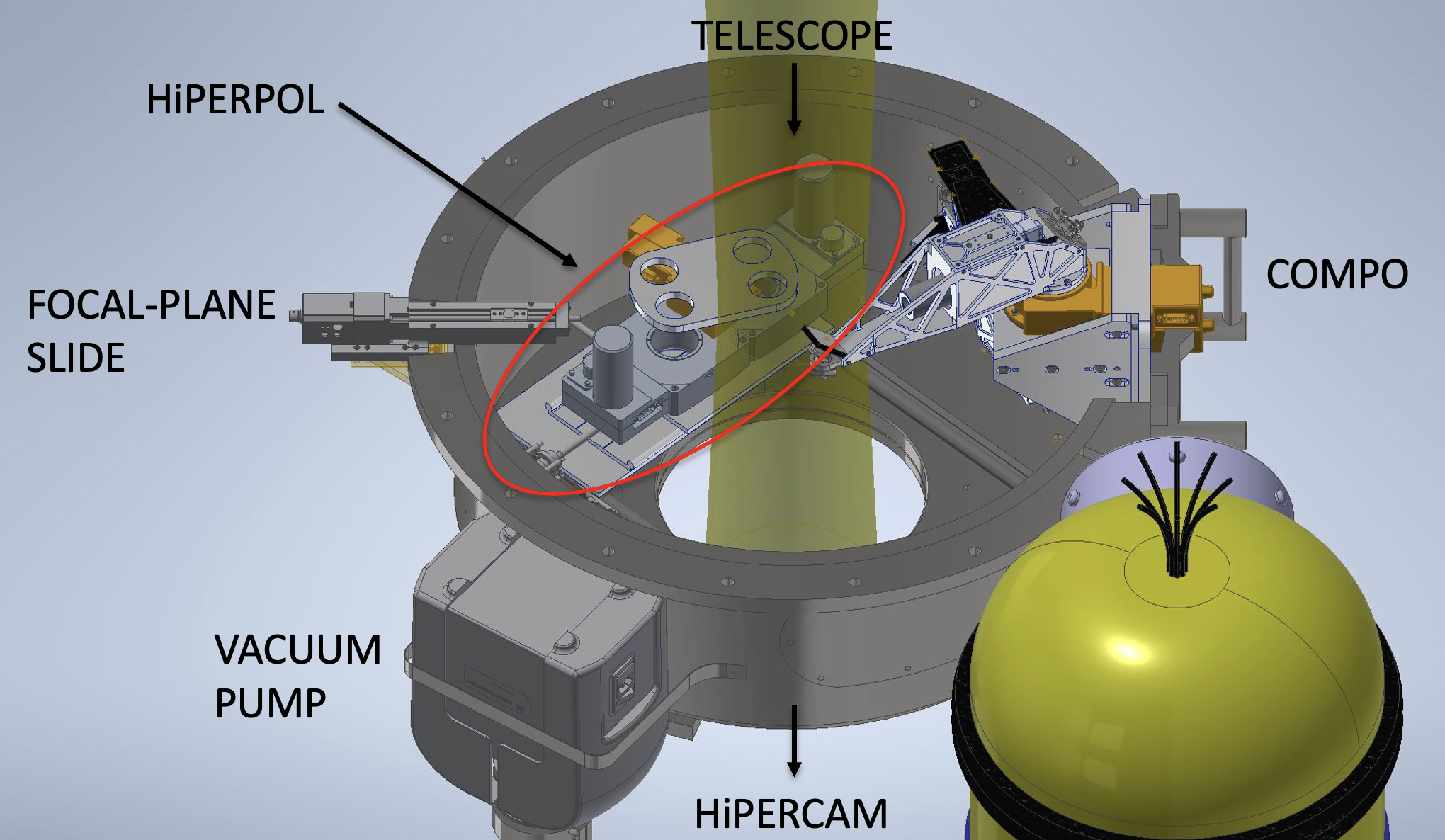}~\includegraphics[width=81.6mm]{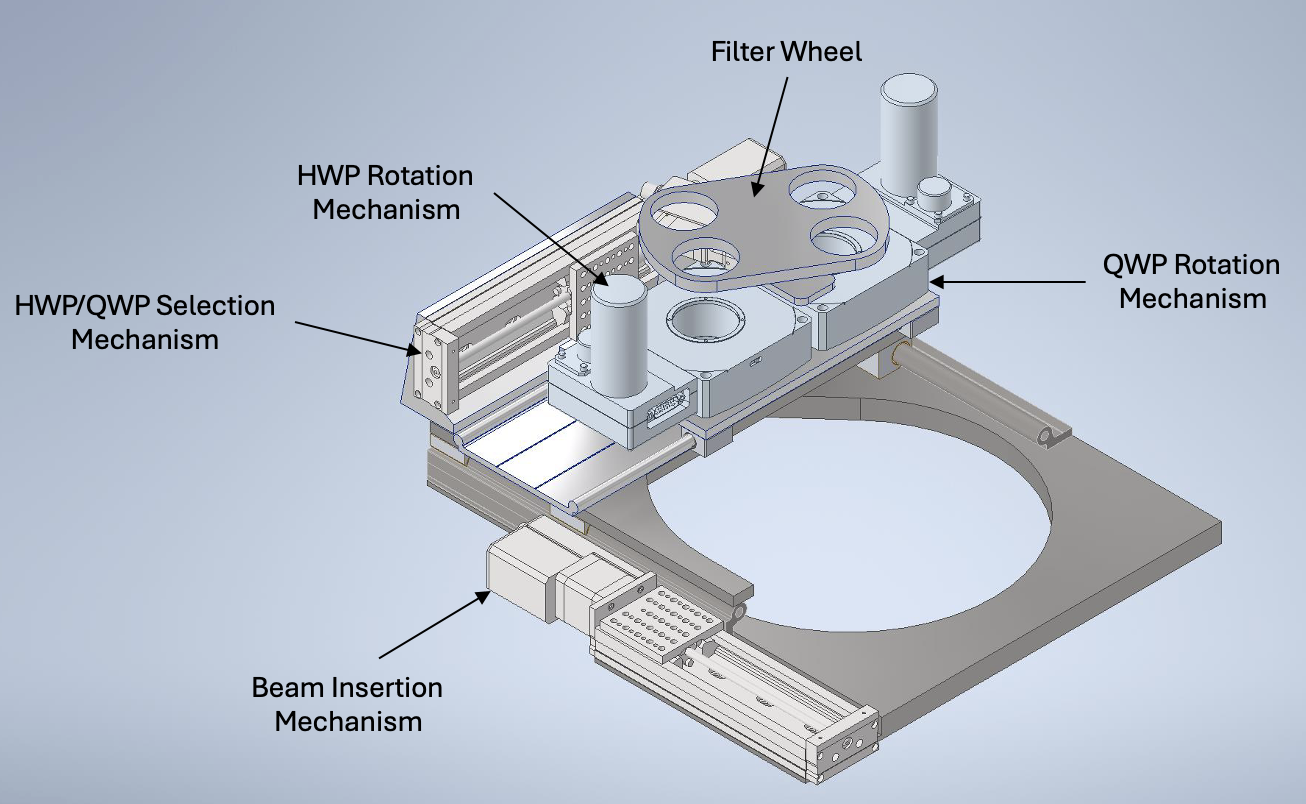}
    \end{tabular}
  \end{center}
  \caption[mech]{\label{fig:mech} CAD images of the HiPERPOL
    mechanical design. {\em Left:} HiPERPOL will sit inside the
    mounting collar on the HiPERCAM rotator (see
    Fig.~\ref{fig:optics}, left) on rails so that the entire unit can
    be slid into and out of the telescope beam using a motorised
    linear stage. The focal-plane slide visible in the image already
    exists and is used by HiPERCAM, but can be used by HiPERPOL to
    install masks for restricting the field of view or for
    alignment. The Comparison Star Pick-Off (COMPO) arms also already
    exist \cite{dhillon21}, and will be used by HiPERPOL to provide
    autoguiding. {\em Right:} A close-up view of HiPERPOL, showing the
    HWP and QWP mounted on a linear stage that allows the user to
    select between them. Below that (not visible) lies the Wollaston
    prism. On the top is the filter wheel, containing the linear
    polarisers, circular polariser and depolariser used for
    calibration and testing.}
\end{figure}

HiPERPOL will be inserted between the GTC focal plane and the HiPERCAM
collimator, and will adopt a dual-beam polarimeter design, as shown in
Fig.~\ref{fig:optics}. HiPERPOL will be composed of three main
components: a filter wheel containing the polarising and depolarising
optics required for testing and calibration, a modulator slide
containing a half-wave plate (HWP) for linear and a quarter-wave plate
(QWP) for circular polarimetry, and a Wollaston prism analyser. The
Wollaston prism splits the field into $o$- and $e$-beams, which are
then fed into HiPERCAM to produce two images of the source
approximately $\sim$30'' across on each of the five CCDs (see
Fig.~\ref{fig:ccd}). Motorised stages will be used to allow
astronomers to switch between the various operational modes of
HiPERPOL and HiPERCAM, as shown in Tab.~\ref{tab:modes} and
Fig.~\ref{fig:mech}, allowing users to switch between photometry and
linear and circular polarimetry in a matter of seconds.

\begin{table}[bh]
  \caption{Operational modes of HiPERPOL showing
    the required location of each optical component (IN the telescope
    beam, or OUT of the beam).}
  \label{tab:modes}
  \begin{center}       
    \begin{tabular}{lccccc}
      \hline
      \hline
      Operational Mode & Analyser & HWP & QWP & Polariser & Depolariser \\ 
      \hline
      Photometry & OUT & OUT & OUT & OUT & OUT \\
      Linear polarimetry & IN & IN & OUT & OUT & OUT \\
      Linear polarimetry efficiency & IN & IN & OUT & IN & OUT \\
      Instrumental linear polarimetry & IN & IN & OUT & OUT & IN \\
      Circular polarimetry & IN & OUT & IN & OUT & OUT \\
      Circular polarimetry efficiency & IN & OUT & IN & IN & OUT \\
      Instrumental circular polarimetry & IN & OUT & IN & OUT & IN \\
      \hline
    \end{tabular}
  \end{center}
\end{table}

\begin{figure}[ht]
  \begin{center}
    \begin{tabular}{c}
      \includegraphics[width=8.4cm]{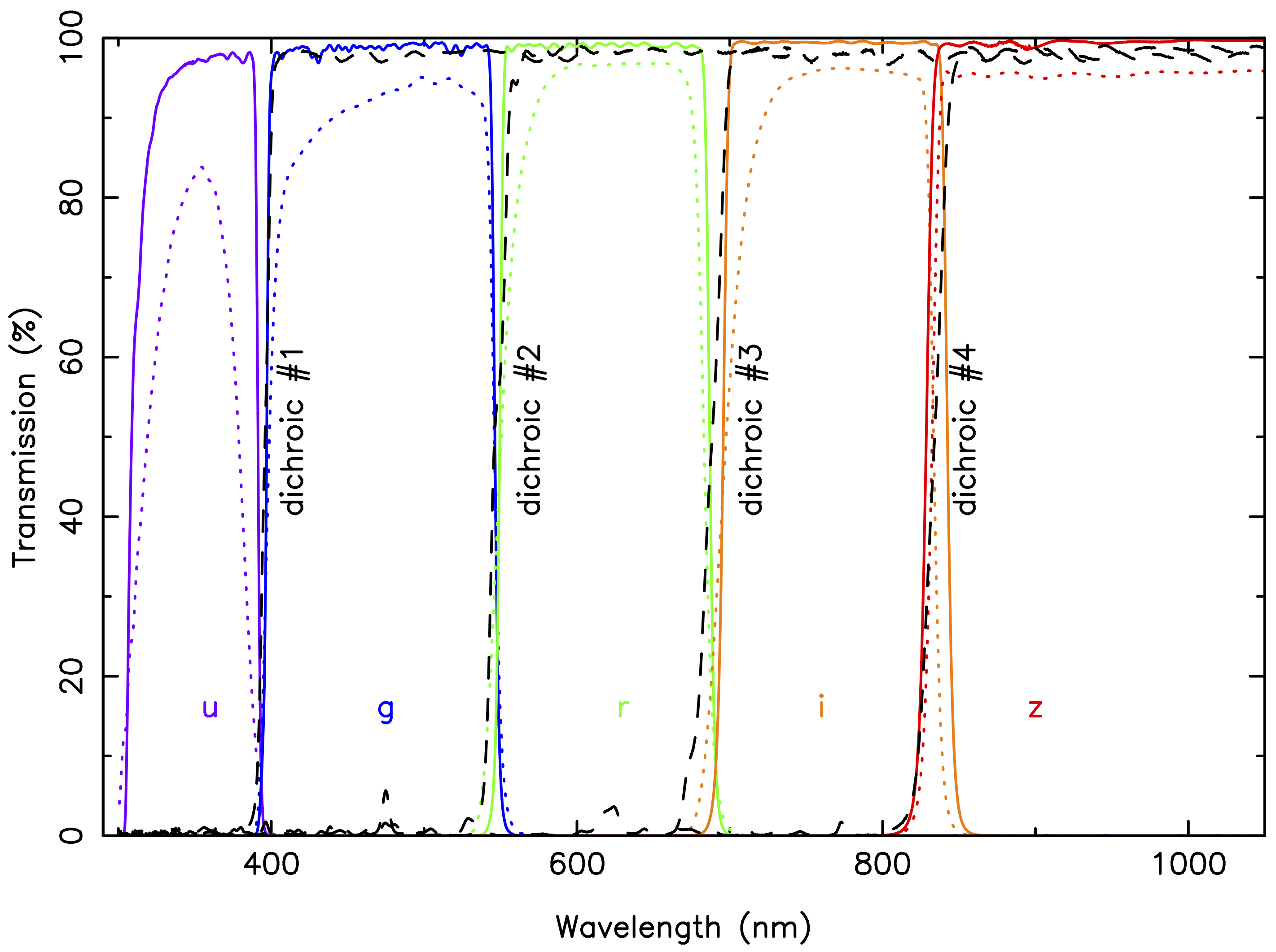}~\includegraphics[width=8.4cm]{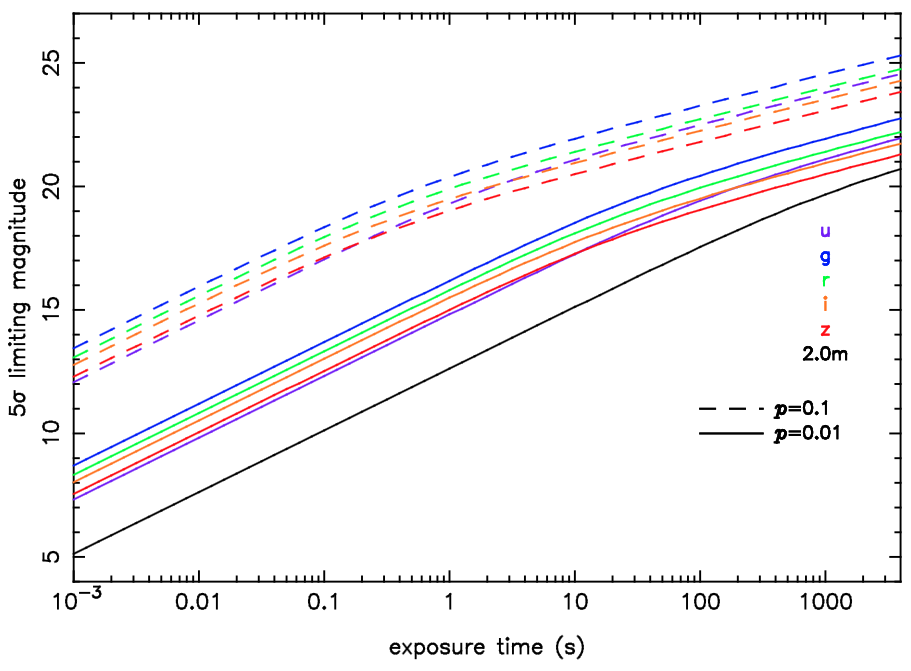}
    \end{tabular}
  \end{center}
  \caption[perf]{\label{fig:perf} {\em Left:} The coloured, dotted
    lines show the transmission curves of the $ugriz$ filter set used
    by SDSS, and the solid lines show the improved `Super SDSS' filter
    set that we developed for use in HiPERCAM\cite{dhillon21}, which
    are much more sensitive. The black dashed curves show the
    transmission curves of the four HiPERCAM dichroic beamsplitters
    that define the five simultaneous bandpasses. {\em Right:} The
    5$\sigma$ limiting magnitude of a source in which
    1\%\ polarisation can be detected with HiPERPOL on the GTC (solid
    curves), and in which 10\%\ polarisation can be detected (dashed
    curves), plotted as a function of exposure time. The different
    coloured curves represent the $ugriz$ HiPERCAM filters. For
    comparison, the single black curve shows the 5$\sigma$ $g$-band
    limiting magnitude for 1\%\ polarisation if HiPERPOL is mounted on
    a 2.0\,m telescope instead of the 10.4\,m GTC. The following have
    been assumed for the calculations: equation 10 of \cite{patat06},
    which includes the number of waveplate positions ($N$=4) and the
    signal-to-noise ratio of the intensity image assuming just shot
    noise from the target and sky, and no detector noise, which is
    mostly negligible in this context; the measured zero points of
    HiPERCAM on the GTC, degraded by 10\% to allow for throughput
    losses in the HiPERPOL optics; typical dark Moon sky brightness
    and extinction for La Palma; 0.8 arcsec seeing and unity airmass;
    the 2.0\,m has the same focal ratio as the GTC, so the platescale
    is proportional to the ratio of the aperture diameters; CCD
    binning of 4$\times$4 for GTC and 1$\times$1 for the 2.0\,m
    telescope (giving approximately 2 CCD pixels across the seeing
    profile in both telescopes and hence a fair signal-to-noise ratio
    comparison).}
\end{figure}

During 2024-2025, we performed a detailed feasibility study of
HiPERPOL that allowed us to determine the cost of HiPERPOL, verify
that the module fits within the available space and mass envelope, and
confirm that HiPERPOL will have the required polarimetric performance,
providing: dual-beam linear and circular imaging polarimetry in 5
colours ($ugriz$) simultaneously, on sub-second timescales, with a
polarimetric accuracy of better than 0.1\%, and the sensitivity to
detect polarisation of 10/1\% in objects of $g\sim25/23$ mag in 1 hour
of exposure, respectively, and polarisation of 10/1\% in objects of
$g\sim20/16$ mag in 1 sec of exposure, respectively (see
Fig.~\ref{fig:perf}). The dual-beam polarimeter design we have adopted
for HiPERPOL ensures that any instrumental polarisation induced by the
optics, such as the dichroic beamsplitters, can be corrected, as
successfully demonstrated on-sky by Piirola et
al. (2021)\cite{piirola21}. The telescope polarisation induced by the
tertiary mirror of the GTC will be corrected using extensive
observations of unpolarised stars across the whole range of rotator
angles, as successfully demonstrated on-sky by Wiersema et
al. (2018)\cite{wiersema18}.

\section{Conclusions}

In summary, by feeding light into HiPERCAM on the GTC, HiPERPOL will
become the world’s most sensitive astronomical polarimeter in the
optical, with the ability to measure the linear and circular
polarisation of sources across a $\sim$30'' field of view
simultaneously in $ugriz$ on sub-second timescales.

We are currently seeking funding for the HiPERPOL project, which we
expect to take two years to design, build and commission on the GTC,
with an expected date of first light at the end of 2029.

\acknowledgments 

The construction of HiPERCAM was funded by the European Research
Council under the European Union’s Seventh Framework Programme
(FP/2007-2013) under ERC-2013-ADG Grant Agreement no. 340040
(HiPERCAM). The operation of HiPERCAM is funded by the United
Kingdom’s Science and Technology Facilities Council under grant
ST/Z000033/1. The Gran Telescopio Canarias is installed at the Spanish
Observatorio del Roque de los Muchachos of the Instituto de
Astrof\'{i}sica de Canarias, on the island of La Palma. VSD is
supported by a Leverhulme Research Fellowship (RF-2025-297/9) and the
Spanish Ministry of Science, Innovation and Universities
(PID2023-151588NB-I00).

\bibliography{report} 
\bibliographystyle{spiebib} 

\end{document}